\documentclass[11pt,a4paper]{article}
\usepackage{imports}

\newcommand{\tO}{\ensuremath{\widetilde O}}

\newcommand{\tp}{^{\mkern-1.5mu\mathsf{T}}}
\def\tp{^\top}
\newcommand{\pinv}{^{\dagger}}
\newcommand{\inv}{^{-1}}

\def\Bigbar#1{\mathrel{\left|\vphantom{#1}\right.\n@space}}

\newcommand{\eps}{\varepsilon}
\newcommand{\R}{\mathbb{R}}

\newcommand{\one}{\mathbbb{1}}

\let\bar\overline

\def\one{\mathbbm{1}}

\newcommand{\range}{\operatorname{range}}
\newcommand{\diag}{\operatorname{diag}}

\begin{document}

\title{Single Electrical Routing is an Optimal Oblivious Routing}
\date{}
\author[1]{Gramoz Goranci}
\affil[1,4]{Faculty of Computer Science, University of Vienna, Austria}
\author[2]{Monika Henzinger}
\affil[2]{Institute of Science and Technology Austria (ISTA), Austria}
\author[3]{Harald R\"acke}
\affil[3]{Technical University Munich, Germany}
\author[4]{A. R. Sricharan}
\affil[4]{University of Macau, Macau}
\maketitle

\begin{abstract}
We prove that for every capacitated, undirected graph on $n$ vertices, there is a
choice of edge resistances for which the resulting electrical-flow routing is
an $O(\log n)$-competitive oblivious routing. This guarantee is optimal due to
an $\Omega(\log n)$ lower bound, which holds even on grid graphs. Our result
also extends to the setting where routing costs are measured by the
$\ell_p$-norm of the edge loads. Previously, the same competitive ratio was
known only for convex combinations of $\Omega(\sqrt{m})$ electrical routings
[Goranci, Henzinger, Räcke, Sachdeva, Sricharan, ITCS ’24],
or for convex combinations of $\Omega(m)$ tree routings [Räcke STOC '08,
Englert, Räcke FOCS '09]. By contrast, our result shows that a single
electrical routing suffices. This is striking, since even within the classical
tree-embedding framework for oblivious routing, it remains unknown whether a
single-tree routing can achieve optimal competitive ratio. \end{abstract}

\vfill
{\small
\section*{Acknowledgements}

The initial proofs of the results in this paper were generated in conversation with ChatGPT 5.5 Pro. The authors have verified and rewritten the proofs to improve readability and presentation, and to explain the intuition behind the technical ideas.

\noindent\begin{minipage}[t]{\dimexpr\linewidth-5.5cm\relax}%
\vspace{0pt}%
\indent This research was supported by the European Research Council (ERC) under the European Union's Horizon 2020 research and innovation programme (Grant agreement No.\ 101019564), and the Austrian Science Fund (FWF) under grant DOI 10.55776/Z422.
\end{minipage}
\begin{minipage}[t]{5cm}%
\vspace{0pt}%
\includegraphics[width=5cm]{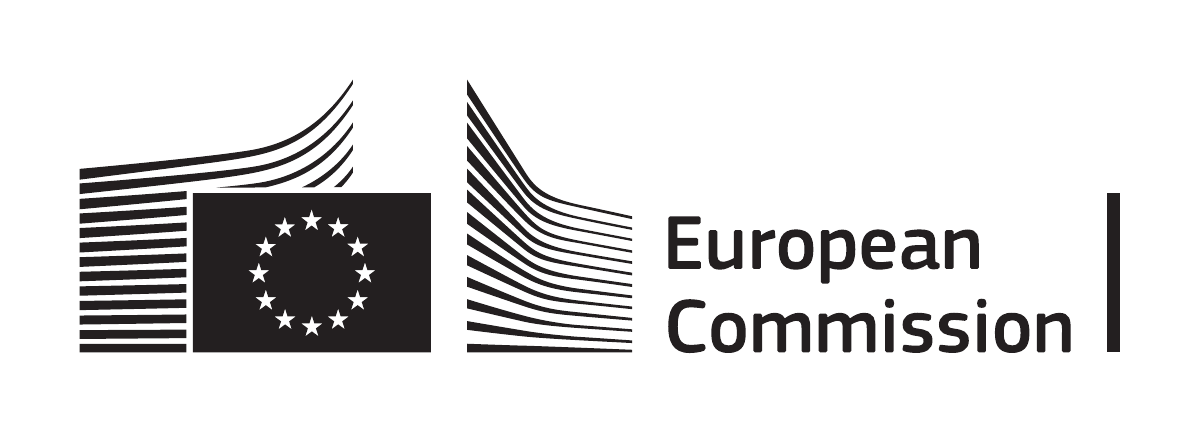}%
\end{minipage}

\noindent For open access purposes, the authors have applied a CC BY public copyright license to any author-accepted manuscript version arising from this submission. Views and opinions expressed are however those of the author(s) only and do not necessarily reflect those of the European Union or the European Research Council Executive Agency. Neither the European Union nor the granting authority can be held responsible for them.
 }

\newpage

\def\suggestion #1{{\color{blue}#1}}
\section{Introduction}
Routing traffic efficiently through a network is a fundamental problem in
combinatorial optimization and the design of communication networks.
A central
objective is to minimize \emph{congestion}, that is, the maximum load incurred
on any edge relative to its capacity. In many applications, however, traffic
demands are not known in advance or may vary over time, making it impractical
to compute a routing tailored to each demand instance. \emph{Oblivious routing}
addresses this challenge by fixing a routing strategy in advance, independent
of the demand, while seeking performance that is competitive with the optimal
demand-aware routing.

Most oblivious routing schemes for general undirected graphs are based on tree
embeddings. Routing on a fixed tree embedding is particularly simple, since
every pair of vertices is connected by a unique path, and routing reduces to
sending flow along this tree structure. The basic idea is to replace the graph
$G$ by a tree that contains the vertices of $G$.
The tree is then
assigned capacities so that every multicommodity demand that is feasible in $G$
can be routed in the tree. The tree is subsequently embedded back into $G$,
and the resulting congestion determines the competitive ratio of the oblivious
routing scheme. This tree-based approach was introduced by Räcke \cite{Rae02} and
later refined, simplified, and made algorithmically efficient by Harrelson,
Hildrum, and Rao~\cite{HHR03} and Räcke, Shah, and Täubig~\cite{RST14}.
Räcke~\cite{Rae08} extended this framework to distributions over trees: he showed
that by embedding a distribution over $O(m)$ trees one can obtain an
$O(\log n)$-competitive oblivious routing scheme, which is optimal due to the $\Omega(\log n)$ lower bound on grid graphs~\cite{BL99lb}.
Overall, this line of work has established tree embeddings as the dominant
framework for oblivious routing in undirected graphs.
A natural open question is whether a single tree can achieve the optimal competitive ratio of $O(\log n)$, or if a distribution over trees is necessary.

A conceptually different approach is to use \emph{electrical flows}. In this
approach, each demand is routed as the corresponding minimum-energy flow in the
underlying graph, viewed as an electrical network. Kelner and
Maymounkov~\cite{KM11electric} and independently Lawler and
Narayanan~\cite{LN09mixing} have shown that oblivious routing via electrical
flows is $O(\Phi^{-2}\log n)$-competitive in graphs with edge expansion $\Phi$.
This holds w.r.t.\ any $\ell_p$-norm ($p\in[1,\infty]$) simultaneously. Subsequently, Florescu, Kyng, Gutenberg, and
Sachdeva~\cite{FKGS24electric} improved this to a competitive ratio of
$O(\Phi^{-|1-2/p|}\log n)$.\footnote{\label{fn:improve} The original results of \cite{FKGS24electric} and \cite{DBLP:conf/innovations/GoranciHRSS24} give a bound of $O(\log^2 n)$ from the $\ell_2$-localization result of \cite{SRS18local}, which can be improved to
  $O(\log n)$ using the recent result of \cite{GNS26localization}.}

While these results show that a single electrical routing is powerful on
graphs with large edge expansion, they do not extend to arbitrary undirected graphs.
A recent line of work by Goranci, Henzinger, Räcke, Sachdeva, and Sricharan%
~\cite{DBLP:conf/innovations/GoranciHRSS24} addresses this limitation by considering convex combinations of
electrical routings. In their framework, multiple electrical routings---each
corresponding to a different choice of edge resistances---are combined into a
single oblivious routing scheme. In particular, they show that combining
$O(\sqrt{m})$ electrical routings yields an $O(\log n)$-competitive oblivious
routing scheme, matching the optimal competitive ratio of $O(\log n)$.\cref{fn:improve}

This naturally raises the question of whether a single electrical routing
already suffices to achieve optimal oblivious routing guarantees on arbitrary
undirected graphs. In this paper, we answer this question affirmatively. In
particular we prove the following theorem.

\begin{theorem}[Main theorem]
For every undirected graph $G$ and every $p\in[1,\infty]$, there exists a choice of edge resistances such that the corresponding electrical-flow routing is $O(\log n)$-competitive with respect to the $\ell_p$-norm of the edge loads.
\end{theorem}

This shows that electrical routing achieves the optimal $O(\log n)$ competitive
ratio without requiring convex combinations. In contrast, whether the same is
true for tree embeddings remains an open question. The best competitive ratio
currently known for a (randomized) embedding into a single tree is
$O(\log^2 n \log \log n)$, due to Harrelson, Hildrum, and Rao~\cite{HHR03},
whereas allowing convex combinations yields the optimal $O(\log n)$ competitive
ratio~\cite{Rae08}.

This structural collapse from randomized mixtures to a single electrical
routing highlights a stark difference between the state-of-the-art guarantees for electrical routing and tree
embeddings. While convex combinations remain necessary to obtain the best known
guarantees for tree embeddings, a single electrical network suffices for
electrical routing.

We obtain  this result by first  developing a sufficient condition  under which electrical routing with a given choice of resistances achieves a low
competitive ratio. For uncapacitated graphs and the $\ell_\infty$-norm, this condition reduces to the requirement that the square roots of the resistances form an eigenvector of the absolute edge-to-edge transfer matrix. We then prove the existence of such a choice of resistances by  defining a map from resistances to eigenvectors and applying Brouwer's fixed-point theorem.

While our result is existential, designing an efficient procedure to obtain such resistances remains an intriguing open problem, since oblivious routings have been widely used as subroutines in designing fast graph algorithms. Finding a single electrical network could potentially lead to a more direct approach for designing oblivious routings, removing the need for iterative methods that find convex combinations.

\subsection*{Further Related Work}

The concept of oblivious routing was introduced by Valiant and
Brebner~\cite{VB81} in the context of routing on the hypercube. The first
polylogarithmic-competitive oblivious routing schemes for arbitrary undirected
graphs were developed by Räcke~\cite{Rae02}. Most subsequent work on oblivious
routing in general graphs has focused on minimizing congestion via tree
embeddings, leading to a sequence of increasingly powerful and efficient
constructions~\cite{BKR03,HHR03,RST14}. Räcke~\cite{Rae08}
showed that a distribution over trees yields an $O(\log n)$-competitive
oblivious routing scheme, which is optimal.

Englert and Räcke~\cite{ER09} initiated the study of oblivious routing with
respect to $\ell_p$-norms, extending the classical $\ell_\infty$ objective. They
showed that for every $p\ge1$, there exists an $O(\log n)$-competitive
tree-based oblivious routing scheme. Their proof is existential, except for the
case $p=2$. Subsequently, Bhaskara and Vijayaraghavan~\cite{BV11} gave a
polynomial-time algorithm for constructing these oblivious routing schemes for
every $p\ge1$ by developing algorithms for approximating matrix $p$-norms.
Objois and Vladu~\cite{OV26} improve the running time for the $p$-norm
approximation to nearly linear.

For electrical routing, Kelner and Maymounkov~\cite{KM11electric} and Lawler and Narayanan~\cite{LN09mixing} showed that a single
electrical routing achieves polylogarithmic competitive ratio in graphs
with large edge expansion. This works simultaneously for all $\ell_p$-norms.
Florescu, Kyng, Gutenberg, and Sachdeva~\cite{FKGS24electric} improved the
 competitive ratio's dependency on edge expansion from $\Phi^{-2}$ to
$\Phi\inv$. Our result can be viewed as extending this line of work from graphs
with large edge expansion to all undirected graphs.

A key ingredient underlying recent progress on electrical routing is the
\emph{localization} of electrical flows, which measures how much the electrical
flow between the endpoints of edges affect other edges in the
graph.
Schild, Rao, and Srivastava~\cite{SRS18local} established an $O(\log^2 n)$ upper bound
on the $\ell_2$-localization of electrical flows. Recently, Gurel-Gurevich, Nachmias,
and Sachdeva~\cite{GNS26localization} improved this bound to the optimal
$O(\log n)$, resolving the localization conjecture. Besides strengthening the
guarantees for electrical routing, this result is also a key ingredient in our
proof.

Ghaffari, Haeupler, and Zuzic~\cite{GHZ21} introduced the concept of hop-constrained
oblivious routing. This is an oblivious routing scheme that is given an
additional parameter $h$ that can be viewed as an upper bound on the dilation
used by an optimum routing. They show that one can obtain an oblivious routing
scheme that guarantees a congestion of
$\tO(C_h)$ and a dilation of $\tO(h)$, where $C_h$
is the optimum congestion that can be obtained with routing paths of length at
most $h$. They use an extension of tree embeddings to so-called partial
tree embeddings. This gives only polylogarithmic competitive ratio on
the congestion but allows to control the dilation of the routing paths, which
the other schemes cannot.

\section{Preliminaries}
\label{sec:prelim}

\def\cost{\operatorname{cost}}
\def\opt{\operatorname{opt}}

\paragraph{Linear Algebra.}
We let $\one$ denote the all-ones vector. For a set
$S$, let $\one_S$ denote its indicator vector; if
$S=\{s\}$ is a singleton, we simply write $\one_s$.
For a matrix $M$, we write $\bar M$ for its entrywise absolute value.
We denote a vector with strictly positive entries
by $v > 0$, and nonnegative entries by $v \ge 0$.

\paragraph*{Norms.}
Throughout the paper, all vector norms are assumed to be monotone, i.e., if
$|x_i|\le |y_i|$ for every coordinate $i$, then $\|x\|\le\|y\|$. Every vector
norm $\|\cdot\|$ induces a matrix norm
\[
\|A\|:=\max_{\|x\|=1}\|Ax\|\enspace.
\]
In particular, we write $\|\cdot\|_p$ for the $\ell_p$ norm on vectors and
also for its induced matrix norm. We use the following well-known property
of the $\ell_2$ norm repeatedly in our proofs.

\begin{restatable}{fact}{radiusisnorm}
\label{lem:radiusisnorm}
Let $H$ be a symmetric matrix whose largest magnitude eigenvalue is $\lambda$. Then
$
\|H\|_{2} = |\lambda|.
$
\end{restatable}

\paragraph{Simplex.}
The $m$-simplex is given by
$\Delta_m = \{ r \in \R^m \mid r \ge 0, \|r\|_1 = 1 \}$. Its relative interior
is denoted by $\Delta_m^\circ = \{ r \in \Delta_m \mid r > 0 \}$.

\subsection{Oblivious Routing}

\paragraph{Graphs.}
We consider undirected graphs $G=(V,E,u)$ with
$n=|V|$ vertices and $m=|E|$ edges, where each edge
$e\in E$ has capacity $u_e>0$, and use $U = \diag(u)$.
We fix an arbitrary orientation of every
edge solely to define the signs of flows.
Let $B\in\mathbb R^{E\times V}$ denote the signed edge--vertex incidence
matrix. For an edge $e=(u,v)$ oriented from $u$ to $v$, the $e$-th row of
$B$ equals $\one_u\tp-\one_v\tp$.

\paragraph{Single commodity Flow.}
A single commodity \emph{demand} is a vector $d \in \mathbb{R}^V$ satisfying
$\one^\top d= 0$.
A single commodity \emph{flow} is a vector $f \in \mathbb{R}^E$, assigning a
signed value to each edge. The induced net flow (or divergence) at the vertices
is given by
$B^\top f \in \mathbb{R}^V$.
We say that flow $f$ \emph{routes} demand
$d$ if $B^\top f = d$.

\paragraph{Multicommodity Flow.}
A multicommodity \emph{demand} is a matrix $D\in\mathbb{R}^{V\times k}$ with
$\one^\top D=0$, i.e., every column of $D$ is a single commodity demand vector.
A \emph{multiflow} is a matrix $F\in\mathbb{R}^{E\times k}$ that
has flow vectors as columns. We say a flow $F$ routes demand $D$ if $B^\top F=D$.

\paragraph*{Absolute and Relative Edge Loads.}
A multiflow $F$ has \emph{absolute edge loads} $\bar{F}\one$ and \emph{relative edge
loads} $U^{-1}\bar{F}\one$, respectively, where $U=\diag(u_e)$ is
the diagonal matrix of edge capacities.
Note that this definition crucially uses $\bar{F}$ instead of $F$ to disallow cancellations of flows of different commodities that traverse an edge in opposite directions.

\paragraph*{Cost.}
For a given monotone vector-norm $\|\cdot\|$, the \emph{cost} of multiflow $F$ is
$\cost(F, \| \cdot \|):=\|U^{-1}\bar{F}\one\|$.
For a multicommodity demand $D$ and a norm $\|\cdot\|$ we use
\begin{equation*}
\opt(D, \| \cdot \|):=\min_{\{F:B^\top F=D\}}\|U^{-1}\bar{F}\one\|
\end{equation*}
to denote the cost of routing demand $D$ with an optimal flow.

\paragraph{Oblivious Routing.}
A (linear) oblivious routing scheme is a matrix $M\in \mathbb{R}^{E\times V}$
such that for a demand vector $d$, $Md$ specifies a flow that routes demand
$d$, i.e., $B^\top Md=d$. Most oblivious routing schemes like e.g.\ electrical
flow routing or routing via tree embeddings are linear oblivious routing
schemes.
The competitive ratio of the oblivious routing scheme $M$ w.r.t.\ norm
$\|\cdot\|$ is defined as
\begin{equation*}
\rho(M, \| \cdot \|) := \max_D\frac{\cost(MD, \| \cdot \|)}{\opt(D, \| \cdot \|)}\enspace.
\end{equation*}
We use $\rho_p$ for $\ell_p$ norms, and to reduce clutter, we
drop the $\|\cdot\|$ when the norm is clear from the context.

\paragraph*{Transfer Matrix.}
The transfer matrix
$T\in\mathbb R^{E\times E}$ of an oblivious routing scheme describes how unit edge demands are routed.
For an oriented edge
$e=(u,v)$, let
$d_e=\one_u-\one_v$, which is precisely the $e$-th column of $B^\top$.
The $e$-th column of $T$ is the flow
$Md_e$, so $T=MB^\top$.
The matrix $\bar T$ is called the absolute transfer matrix.

The following lemma from \cite{FKGS24electric} gives a characterization of the
competitive ratio of linear oblivious routing schemes for any monotone norm.
For completeness we provide a proof in the appendix.

\begin{restatable}[Lemma A.4 in \cite{FKGS24electric}]{lemma}{fkgscompratio}
\label{lem:fkgscompratio}
The competitive ratio of a linear oblivious routing scheme $M$ w.r.t.\ a
monotone vector norm $\|\cdot\|$ in a graph represented by edge capacities $U$ is
\begin{equation*}
\rho(M, \| \cdot \|)=\|U^{-1}\bar{MB^\top}U\|=\|U^{-1}\bar{T}U\|\enspace.
\end{equation*}
\end{restatable}

\noindent
This implies the following corollary for congestion minimization.

\begin{corollary}
\label{cor:compratio}
The competitive ratio of an oblivious routing scheme $M$ w.r.t.\ the
$\ell_\infty$-norm is $\|U^{-1}\bar{T}U\one\|_\infty$.
\end{corollary}
\begin{proof}
For the $\ell_\infty$-norm, the vector $x$ chosen in the maximization of
$\|U^{-1}\bar{T}Ux\|/\|x\|$ is just $\one$.
\end{proof}

\subsection{Electrical Routing}

\paragraph*{Laplacian and Routing.}
Given a graph $G$ and a vector $r \in \R^E_{>0}$ of resistances, the
Laplacian with conductances $R^{-1}=\diag(r)^{-1}$ is given by $L_r = B\tp R\inv B$.
The \emph{electrical routing matrix} corresponding to resistances $r$ is given by
$M_r=R\inv B L_r\pinv \in \R^{E \times V}$, which translates vertex demands $d \in \R^V$ into
current flows $f \in \R^E$ that route these demands. Hence, it can be viewed as an oblivious
routing scheme.

\paragraph*{Transfer Current Matrix.}
The transfer current matrix corresponding to the electrical oblivious routing above is given by $T_r = R\inv B L_r\pinv B\tp$.
Our proofs rely on the symmetrized variant of this matrix:
\[
    \Pi_r := \sqrt{R}\inv B L_r\pinv B\tp \sqrt{R}\inv = \sqrt{R}\,T_r\sqrt{R}\inv.
\]

This translation between $T_r$ and $\Pi_r$ allows us to state the competitive ratio of electrical routing for congestion in terms of the symmetrized absolute transfer current matrix $\bar{\Pi}_r$.

\begin{restatable}{lemma}{compratio}
\label{lem:compratio}
Given an uncapacitated graph $G$ and resistances $r > 0$, the competitive ratio
of electrical routing with respect to resistances $r$ for the $\ell_\infty$ norm is given by
\[
\rho_\infty(M_r) = \|\sqrt{R}\inv\,\bar{\Pi}_r\sqrt{R}\,\one\|_\infty
= \max_e \frac{(\bar{\Pi}_r \sqrt{r})_e}{\sqrt{r_e}}
.
\]
\end{restatable}
\begin{proof}
This directly follows from \cref{cor:compratio} when using the fact that the
graph is uncapacitated and that the absolute transfer matrix is $\bar{T}_r=\sqrt{R}^{-1}\,\bar{\Pi}_r\sqrt{R}$.
\end{proof}

\paragraph*{Localization.}
Gurel-Gurevich, Nachmias, and Sachdeva~\cite{GNS26localization} give the
asymptotically optimal bound on the localization factor $\Lambda$ of electrical
flows in the following lemma, improving on the bound of $O(\log^2 n)$ by
Schild, Rao, and Srivastava~\cite{SRS18local}. Note the use of the absolute value matrix
$\bar{\Pi}_r$ in the lemma below.

\begin{restatable}[Localization~\cite{GNS26localization}]{lemma}{localization}
\label{lem:localization}
For every graph $G$ on $n$ vertices with resistances $r > 0$, for $\Lambda = 2 \ln n$,
\[
\| \bar{\Pi}_r \|_{2} \le \Lambda.
\]
\end{restatable}

\subsection{Fixed Point and Spectral Tools}

\begin{restatable}[Brouwer's Fixed Point Theorem]{theorem}{brouwer}
\label{thm:brouwer}
Let $K$ be a non-empty convex compact subset of the Euclidean space.
Any continuous map $F: K \to K$ has a fixed point, i.e., an $x^* \in K$ such that $F(x^*) = x^*$.
\end{restatable}

\begin{restatable}[Perron-Frobenius]{theorem}{perronfrobenius}
\label{thm:perronfrobenius}
Let $H \in \R^{m \times m}_{>0}$ be a matrix with strictly positive entries. Then
\begin{enumerate}
    \item $H$ has a unique maximum eigenvalue $\lambda > 0$, and all other eigenvalues have $|\lambda'| < \lambda$.
    \item $\lambda$ has a corresponding unique eigenvector $v$ (wlog with $\|v\|_2 = 1$) with all coordinates positive, and any other eigenvector of $H$ has at least one non-positive or non-real entry.
\end{enumerate}
\end{restatable}

\paragraph{Perron root and Perron vector.}
Given a strictly positive matrix $H > 0$, we refer to $\lambda$ from
\cref{thm:perronfrobenius} as its Perron root, and $v$ as its Perron
vector.

\section{Congestion Minimization on Uncapacitated Graphs}
\label{sec:singleelectric}

To highlight the main ideas in the proof, first consider the special case of minimizing congestion ($p = \infty$) on uncapacitated graphs.
Suppose an oracle provides us with an eigenvector $v$ of the
absolute symmetric transfer current matrix $\bar{\Pi}_r$ which additionally satisfies
$v_e = \sqrt{r_e}$. We claim that this simplifies our life a lot, since the competitive ratio of the corresponding electrical routing
is then easily bounded by
\begin{align*}
\rho_\infty(M_r)
&= \| \sqrt{R}\inv \bar{\Pi}_r \sqrt{R} \one \|_\infty \tag{by \cref{lem:compratio}} \\
&=  \| V\inv \bar{\Pi}_r V \one \|_\infty \tag{defining $V := \diag(v)$} \\
&= \|V\inv \lambda v\|_\infty \tag{since $v$ is an eigenvector of $\bar{\Pi}_r$} \\
&= | \lambda | \le \| \bar{\Pi}_r \|_2 \tag{by \cref{lem:radiusisnorm}} \\
&\le \Lambda. \tag{by \cref{lem:localization}}
\end{align*}
\noindent
We use the property that $v_e = \sqrt{r_e}$ only in the first line of the
proof, after which the eigenvector property $\bar{\Pi}_r v = \lambda v$ and its
implication that $v_e\inv (\bar{\Pi}_r v)_e = \lambda$ for all $e$ carries us
to the conclusion of the proof. We discuss the properties of the eigenvector in
more detail: since we want the resistances to be strictly positive (to apply
localization), this motivates the use of Perron-Frobenius
(\cref{thm:perronfrobenius}) to obtain such an eigenvector $v$ since it
guarantees a strictly positive eigenvector. However, the matrix $\bar{\Pi}_r$
could possibly have zero entries which precludes the use of Perron-Frobenius.
So we regularize the matrix by adding a tiny positive amount to each entry,
which only degrades the competitive ratio guarantees by a small $\eps$ factor.

We still need that $v_e = \sqrt{r_e}$, and a Perron vector $v$ of $\bar{\Pi}_r$
does not satisfy this requirement in general. We use Brouwer's fixed point
theorem to obtain such an $r^*$ and $v^*$. For a set of resistances
$r \in \Delta_m^\circ$, we define the map
$F: \Delta_m^\circ \to \Delta_m^\circ$ which maps a set of resistances $r$ to the
squared Perron vector of $\bar{\Pi}_r$
\[
F_e: r \mapsto v_e^2
\]
whose range is in $\Delta_m^\circ$ since Perron-Frobenius returns an $\ell_2$
unit vector. A fixed point of this map would correspond to a pair $(r^*, v^*)$
such that $v_e^* = \sqrt{r_e^*}$. Since Brouwer's fixed point theorem
(\cref{thm:brouwer}) requires the space to be a compact set (which
$\Delta_m^\circ$ is not), we restrict ourselves to a truncated simplex
\[
\Delta_m^\delta = \left\{ r \in \Delta_m \mid r_i \ge \delta \text{ for all } i \right\}
\]
for a small enough $\delta$
and show that $F$ satisfies all the conditions required to apply Brouwer's theorem. In particular, we need the following two lemmas for showing continuity of $F$.

\begin{restatable}{lemma}{picontinuous}
\label{lem:picontinuous}
The map $\bar{\Pi}: \R^m_{>0} \to \R^{m \times m}_{\ge 0}$ mapping $r \mapsto \bar{\Pi}_r$ is continuous.
\end{restatable}

\begin{restatable}{lemma}{eigencontinuous}
\label{lem:eigencontinuous}
The map $v: \R^{m \times m}_{>0} \to \R^m_{>0}$ that sends a strictly positive symmetric matrix to its Perron vector is continuous.
\end{restatable}

We defer the proof of these lemmas to the appendix. The workhorse of our proof is the following theorem, which we will apply to the mapping $A = \bar{\Pi}$.

\begin{restatable}{theorem}{fixpt}
\label{thm:fixpt}
Given an $\eps > 0$, $\Lambda \ge 1$, and a map $A: \Delta_m^\circ \to \R^{m
  \times m}$ that is continuous, where for all $r \in \Delta_m^\circ$, the matrix $A(r)$ is symmetric, entrywise non-negative, and
\[
\| A(r) \|_{2} \le \Lambda,
\]
there exists an $r^* \in \Delta_m^\circ$ such that for $v = \sqrt{r^*}$ and $A = A(r^*)$, it holds that
\[
A v \le (\Lambda + \eps) \cdot v
.
\]
\end{restatable}

\noindent
Given this, the bound on the competitive ratio for congestion on uncapacitated graphs is immediate.

\begin{restatable}{theorem}{single}
\label{thm:single}
Let $G$ be an uncapacitated graph, and let $\eps > 0$. There exists a set of resistances $r^* > 0$ such that
\[
\rho_\infty(M_{r^*}) \le \Lambda + \eps,
\]
where $\rho_\infty(M_{r})$ is the competitive ratio of electrical oblivious routing with resistances $r$, and $\Lambda$ is the localization factor from \cref{lem:localization}.
\end{restatable}
\begin{proof}
Let $r \in \Delta_m^\circ$.
We show that $A(r) = \bar{\Pi}_r$  satisfies the properties necessary for applying \cref{thm:fixpt}:
By \cref{lem:picontinuous}, the map $\bar{\Pi}_r$ is continuous.
By definition, the matrix $\bar{\Pi}_r$ is symmetric and non-negative for any $r > 0$.
By \cref{lem:localization}, for any $r > 0$, $\| \bar{\Pi}_r \|_{2} \le \Lambda$. So we can apply \cref{thm:fixpt}.

This gives, for any $\eps > 0$, an $r^* \in \Delta_m^\circ$ such that
\[
\frac{(\bar{\Pi}_{r^*} \sqrt{r^*})_e}{\sqrt{r_e^*}}
\le \Lambda + \eps.
\]
By \cref{lem:compratio}, the left hand side is the competitive ratio of electrical routing with resistances $r^*$.
\end{proof}

We now prove \cref{thm:fixpt}.

\begin{proof}[Proof of \cref{thm:fixpt}]
Set the variables $\tau$ and $\delta$ as
\[
\tau = \frac{\eps}{m}, \quad \text{and} \quad \delta = \left(\frac{\tau}{\Lambda + \eps}\right)^2.
\]
Note that $0< \delta < \tau < \epsilon$.
We work with the truncated simplex
\[
\Delta_m^\delta = \left\{ r \in \Delta_m \mid r_i \ge \delta \text{ for all } i \right\}.
\]
This is non-empty since
\[
m \delta
= m \cdot \frac{\eps^2}{m^2 \cdot (\Lambda + \eps)^2}
< \frac{1}{m}
\le 1.
\]
Define the regularized map $H: \Delta_m^\delta \to \R^{m \times m}$ given by
\[
    H(r) = A(r) + \tau \cdot J,
\]
where $J$ is the all-ones matrix. Note that all entries of $H(r)$ are positive
and we can apply \cref{thm:perronfrobenius}.
Let $\lambda(r)>0$ and $v(r)>0$ be the Perron root and Perron vector of $H(r)$ from \cref{thm:perronfrobenius}.

We define the map $F: \Delta_m^\delta \to \Delta_m^\delta$ (to which we will apply Brouwer's theorem) as
\[
F_i(r) = v_i(r)^2.
\]
It is not a priori clear that the range of this map is indeed $\Delta_m^\delta$. To show that the map is well-defined, we need the following lower bound on $v$. The upper bound on $\lambda$ is used at the very end of the proof.

\begin{restatable}{claim}{vibound}
\label{cla:vibound}
For any $r \in \Delta_m^\circ$, it holds that
$\lambda(r) \le \Lambda + \eps$, and
$v_i(r) \ge \sqrt{\delta}$ for all $i$.
\end{restatable}
\begin{proof}
Fix an $r \in \Delta_m^\circ$, and drop $r$ from the notation.
We have that
\begin{align*}
\lambda
&= \|H\|_{2} \tag{by \cref{lem:radiusisnorm}} \\
&= \|A + \tau J\|_{2} \\
&\le \|A\|_{2} + \tau \cdot \|J\|_{2}  \\
&\le \Lambda + \tau \cdot m = \Lambda + \eps, \tag{by assumption on $\|A\|_{2}$ and \cref{lem:Jnorm}}
\end{align*}
and for each $i \in [m]$, we have that
\begin{align*}
\lambda v_i
&= (Hv)_i \\
&= (Av)_i + \tau \cdot \|v\|_1 \\
&\ge \tau \cdot \|v\|_1 \tag{since $A \ge 0$ and $v \ge 0$}\\
&\ge \tau. \tag{since $\|v\|_1 \ge \|v\|_2 = 1$}
\end{align*}
Putting both these inequalities together, we get that for all $i$,
\[
v_i \ge \frac{\tau} {\lambda} \ge \frac{\tau}{\Lambda + \eps} = \sqrt{\delta}. \qedhere
\]
\end{proof}

Using this, we show that $F$ is well-defined, and also show that it is continuous.

\begin{restatable}{claim}{Fgood}
\label{lem:Fgood}
It holds that $\range(F) \subseteq \Delta_m^\delta$, and that $F$ is continuous.
\end{restatable}
\begin{proof}
Fix an $r \in \Delta_m^\delta$.
Since $v$ is normalized,
\[
\|F(r)\|_1 = \sum_i v_i(r)^2 = \|v(r)\|_2^2 = 1.
\]
Further, for every $i$,
\[
F_i(r) = v_i(r)^2 \ge \delta,
\]
which shows that $\range(F) \subseteq \Delta_m^\delta$.
For continuity, note that $F$ is obtained by composing the following three maps:
\[
H: r \mapsto H(r), \qquad
v: H \mapsto v(H), \qquad
(\cdot)^2 : x \mapsto x^2
.
\]
Since $A$ is continuous by assumption and $H = A + \tau J$, the first map is
continuous. The continuity of the second map is shown in \cref{lem:eigencontinuous}, and the final map is easily seen to be continuous.
\end{proof}

The set $\Delta_m^\delta$ is a non-empty convex compact subset of $\R^m$, and $F$ is a continuous map from that set to itself.
By Brouwer's fixed point theorem (\cref{thm:brouwer}), there exists an $r^* \in \Delta_m^\delta$ such that
\[
r^* = F(r^*),
\]
which for all $i$ gives that
\[
r_i^* = v_i^2
\quad\text{and}\quad
\sqrt{r_i^*} = v_i
\]
where $v = v(r^*)$.
Thus, for any $i$,
\begin{align*}
\frac{1}{\sqrt{r_{\smash{i}}^*}} \cdot \sum_j A_{ij} \cdot \sqrt{r_{\smash{j}}^* }
&= \frac{1}{v_i} \cdot \Big( \sum_j A_{ij} \cdot v_j \Big)\\
&= \frac{(Av)_i}{v_i} \\
&< \frac{(Hv)_i}{v_i}  \tag{since $J > 0$ and $v > 0$} \\
&= \lambda(r^*) \\
&\le  \Lambda + \eps. \tag{by the bound on $\lambda$ from \cref{cla:vibound}}
\end{align*}
Since this holds for all $i$, the theorem follows.
\end{proof}

\mathversion{bold}
\section{\texorpdfstring{$\ell_p$ Oblivious Routing}{lp Oblivious Routing}}
\mathversion{normal}
\label{sec:lpnorm}

A simple corollary of \cref{lem:fkgscompratio} is the following characterization of the competitive ratio for electrical routings, which we show in the appendix.

\begin{restatable}{lemma}{compratioanynorm}
\label{lem:compratioanynorm}
Given a capacitated graph $G$ with capacities $u$ and resistances $r > 0$, the competitive ratio of electrical routing with resistances $r$ for the norm $\|\cdot\|$ is given by
\[
\rho(M_r, \|\cdot\|) = \| (\sqrt{R}U)^{-1} \bar{\Pi}_r (\sqrt{R}U) \|.
\]
\end{restatable}

To discuss an ideal case, we first note the following lemma which can be obtained in a variety of ways,
to convert a guarantee on the eigenvector into a competitive ratio guarantee.%
\footnote{For $A>0$, one could choose $v$ to be the Perron vector
  and $\lambda$ the corresponding eigenvalue. However, we will apply the lemma
with $A=\bar{\Pi}_r$ which may have zero entries, so we can only use the domination condition.}

\begin{restatable}{lemma}{perrontolp}
\label{lem:perrontolp}
Let $p \in [1,\infty]$, and let $A \in \R^{m \times m}_{\ge 0}$ be a symmetric
nonnegative matrix. Suppose there exist $v \in \R^m_{>0}$ and $\lambda \in
\R_{>0}$ such that $A v \le \lambda v$. Then, defining $\theta = 1 - 2/p$ with $2/\infty = 0$,
it holds that
\[
\|V^{-\theta} A V^\theta \|_p \le \lambda\enspace,
\]
where $V = \diag(v)$.
\end{restatable}

Given this, we again consider the ideal case for a fixed $p \in [1, \infty]$. If someone gave us an eigenvector $v$ of $\bar{\Pi}_r$ that satisfied $v_e^\theta = \sqrt{r_e} u_e$ for $\theta = 1 - 2/p$ with eigenvalue $\lambda > 0$, then we are in the clear, since
\begin{align*}
\rho_p(M_r)
&= \| (\sqrt{R}U)\inv \bar{\Pi}_r (\sqrt{R}U) \|_p \tag{by \cref{lem:compratioanynorm}} \\
&=  \| V^{-\theta} \, \bar{\Pi}_r V^\theta \|_p \tag{defining $V := \diag(v)$} \\
&\le \lambda \tag{by \cref{lem:perrontolp}} \\
&\le \| \bar{\Pi}_r \|_2 \tag{by \cref{lem:radiusisnorm}} \\
&\le \Lambda. \tag{by \cref{lem:localization}}
\end{align*}

As in the earlier setting, the condition $v_e^\theta = \sqrt{r_e} u_e$ was useful in the first equivalence, after which the properties of the eigenvector sufficed. We know from the previous section how the fixed point construction to obtain the necessary $r^*$ and $v^*$ proceeds. The only technical detail to note is that due to the presence of $u$, rather than expressing $r_e$ directly as a function of $v_e$, we consider maps from $q \in \Delta_m^\circ$ to retain the proof structure from the earlier setting, and thereby defining
\[
r_e: q \mapsto \frac{q_e^\theta}{u_e^2}
\qquad\text{and}\qquad
F_e: q \mapsto v_e^2
\]
where $v$ is the Perron vector of $\bar{\Pi}_{r(q)}$ with $r$ as above. A fixed point then gives $v_e^\theta = \sqrt{r_e} u_e$, as needed.

We restate the fixed point theorem from \cref{thm:fixpt}, but relabel the indices to use $q$ instead of $r$, since we define the resistances in the $\ell_p$ setting as a function of $q$.

\begin{restatable}{theorem}{lpfixpt}
\label{thm:lpfixpt}
Given an $\eps > 0$, $\Lambda \ge 1$, and a map $A: \Delta_m^\circ \to \R^{m \times m}$ that is continuous, where for all $q \in \Delta_m^\circ$, the matrix $A(q)$ is symmetric, entrywise non-negative, and
\[
\| A(q) \|_{2} \le \Lambda,
\]
then there exists a $q^* \in \Delta_m^\circ$ such that for $v = \sqrt{q^*}$ and $A = A(q^*)$,
\[
A v \le (\Lambda + \eps) \cdot v.
\]
\end{restatable}

Using these tools, the proof of the main theorem follows.

\begin{restatable}{theorem}{lp}
\label{thm:lp}
Let $G$ be a capacitated graph with capacities $u$, and let $\eps > 0$. For every $p \in [1,\infty]$, there exists a set of resistances $r^* > 0$ such that
\[
\rho_p(M_{r^*}) \le \Lambda + \eps,
\]
where $\rho_p(M_r)$ is the $\ell_p$-competitive ratio of electrical oblivious routing with resistances $r$, and $\Lambda$ is the localization factor from \cref{lem:localization}.
\end{restatable}
\begin{proof}
Fix a $p \in [1, \infty]$.
Define the resistance map $r: \Delta_m^\circ \to \R^m_{>0}$ that maps a strictly positive probability vector $q \in \Delta_m^\circ$ to the strictly positive vector $r_e$ below, where $\theta = 1 - (2/p)$ with $2/\infty = 0$.
\[
r_e = \frac{q_e^\theta}{u_e^2}.
\]
We show that $A(q) = \bar{\Pi}_{r(q)}$  satisfies the properties necessary for applying \cref{thm:lpfixpt}:
The map $r$ is continuous since the domain is strictly positive, and
by \cref{lem:picontinuous}, the map $\bar{\Pi}$ is continuous.
By definition, the matrix $\bar{\Pi}_r$ is symmetric and non-negative for any $r > 0$.
By \cref{lem:localization}, for any $r > 0$, $\| \bar{\Pi}_r \|_{2} \le \Lambda$.
Applying \cref{thm:lpfixpt} gives, for any $\eps > 0$, a $q^* \in \Delta_m^\circ$ such that
\[
\bar{\Pi}_r \, v \le \left( \Lambda + \eps \right)  \cdot v
\]
for $r = r(q^*)$ and $v = \sqrt{q^*}$.
Now, applying \cref{lem:perrontolp}, we get that
\[
    \|V^{-\theta}\, \bar{\Pi}_r V^\theta \|_p \le \Lambda + \eps.
\]
Recall that $r = (q^*)^\theta/u^2$. Since
\[
v_e^\theta
= (q_e^*)^{\theta/2}
= \sqrt{r_e} u_e,
\]
we have that $V^\theta = \sqrt{R} U$ with $U=\diag(u)$ and $R=\diag(r)$. This allows us to conclude with \cref{lem:compratioanynorm} that $\|V^{-\theta}\, \bar{\Pi}_r V^\theta\|_p$ is the competitive ratio of electrical routing with resistances $r$.
\end{proof}

We now prove \cref{lem:perrontolp}.

\perrontolp*

\begin{proof}
The lemma is straightforward for $p = \infty$, where $\theta = 1$, which gives
\[
\|V\inv A V\|_\infty=\|V\inv A V\one\|_\infty
\le \|V\inv\lambda v\|_\infty
= \lambda.
\]
For finite $p$, define the matrix
\[P = \lambda\inv \cdot V\inv A V.\]
We have $P\ge0$ and $P$ is sub-stochastic, since
\[
P\one=\lambda\inv V\inv AV\one\le\lambda\inv V\inv\lambda v\le1,
\]
We also have that
$
v_i^2 \cdot P(i,j) = v_j^2 \cdot P(j,i),
$
since
\[
\lambda \cdot v_i^2 \cdot P(i, j)
= v_i^2 v_i\inv A(i, j) v_j
= v_j^2 v_j\inv A(j, i) v_i
= \lambda \cdot v_j^2 \cdot P(j, i)
\]

\noindent
We finally need the following simple extension of Jensen's inequality, which is proven in the appendix.
\begin{restatable}[Sub-stochastic Jensen's inequality]{claim}{jensen}
\label{cla:jensen}
Let $f:\mathbb{R}\rightarrow\mathbb{R}$ be a convex function with $f(0) \le 0$, and
$\lambda_1,\dots,\lambda_\ell$ be nonnegative values with $\sum_i\lambda_i\le
1$. Then
$f({\textstyle{\sum_i}\lambda_ix_i})\le{\textstyle\sum_i}\lambda_if(x_i)$.
\end{restatable}

\noindent
For any $x \in \R^m$, we have that
\begin{align*}
\| V^{-\theta} A V^{\theta} x \|_p^p
&= \lambda^p \cdot \| V^{1-\theta} P V^{\theta-1} x \|_p^p \tag{as $P=\lambda^{-1}V^{-1}AV$}\\
&= \lambda^p \cdot \sum_i v_i^2 \Big|\sum_j P(i, j) v^{-2/p}_jx_j\Big|^p \\
&\le \lambda^p \cdot \sum_i v_i^2 \Big( \sum_j P(i, j) v_j^{-2}|x_j|^p \Big) \tag{by sub-stochastic Jensen's inequality} \\
&= \lambda^p \cdot \sum_j  v_j^{-2}|x_j|^p \cdot \Big( \sum_i v_i^2 P(i, j) \Big)  \tag{changing order of summation}\\
&= \lambda^p \cdot \sum_j |x_j|^p \cdot \Big( \sum_i P(j, i) \Big)  \tag{as $v_i^2 \cdot P(i,j) = v_j^2 \cdot P(j,i)$}\\
&\le \lambda^p \cdot \sum_j |x_j|^p  \tag{by sub-stochasticity of $P$} \\
&= \lambda^p \cdot \|x\|_p^p
.\tag*{\qedhere}
\end{align*}
\end{proof}

\appendix

\section{Omitted Proofs}

\fkgscompratio*
\begin{proof}
Fix a norm $\| \cdot \|$ and drop it from the notation.
By definition, the competitive ratio is given by
\begin{equation}
\label{eqn:congestiondefinition}
\rho(M) = \max_D\frac{\cost(MD)}{\opt(D)}
= \max_F \frac{\cost(MB^\top F)}{\cost(F)}
= \max_F \frac{\cost(T F)}{\cost(F)}
\enspace.
\end{equation}
We will show that the flow $F$ in the above maximization
can be assumed to contain $m$ commodities, and to be of the form
$UW$ for $W = \diag(w)$ of some non-negative vector $w$ (i.e., $u_e w_e$ is
sent between the endpoints of $e$).
With this assumption \cref{eqn:congestiondefinition} turns into
\begin{equation*}
\begin{split}
\rho(M)
&= \max_{w \ge 0}\frac{\cost(TUW)}{\cost(UW)}
 = \max_{w \ge 0}\frac{\|U^{-1}\bar{TUW}\one\|}{\|U^{-1}\bar{UW}\one\|}\\
&= \max_{w \ge 0}\frac{\|U^{-1}\bar{T}Uw\|}{\|w\|}
 =\|U^{-1}\bar{T}U\|
\enspace,
\end{split}
\end{equation*}
which gives the lemma.

It remains to prove that the assumption holds without loss of generality. Let
$F^* \in \R^{E \times k}$ denote the optimum flow that is used in the maximization
of \cref{eqn:congestiondefinition}. We now successively change the flow (which also changes the demand)
in a sequence $F^* \to F^a \to F^b \to F'$ such that the cost of the flow does not change,
while the cost for routing the demand
obliviously might increase. At the end, we will have $F' = UW$ for some $w \ge 0$.

We first convert the $k$-commodity flow $F^* = (f^*_1, \ldots, f^*_k)$ into an $(E \times k)$-commodity flow $F^a$,
where the $(e, i)$-th commodity flow is $F^*_{e, i}$ across a single edge $e$, in the same direction as in $F^*$. The $(e,i)$-th column of the $E \times (E \times k)$ matrix $F^a$ is given by
\[
f^a_{(e, i)} = F^*_{e, i} \cdot \one_e
\]
Next, we define $F^b$ by forcing the flow $F^a$ to go in the same direction as the arbitrary orientation chosen for flows in $G$. Formally, $F^b = \bar{F^a}$. Finally, we collect all the flow of $F^b$ on an edge $e$ across multiple commodities (which are now unidirectional), to define the $E \times E$ diagonal matrix $F'$ with $e$-th column
\[
f'_{e} = \sum_{i=1}^k f^b_{(e, i)}
\]
To see that the costs of all constructed flows remain the same, note that
\[
\bar{F^*}\, \one
= \bar{F^a}\, \one
= \bar{F^b}\, \one
= \bar{F'}\, \one
,
\]
and so pre-multiplying by $U\inv$ and taking a norm preserves the equalities as well.
We will show that
\[
\bar{TF^*}\, \one
\le \bar{TF^a}\, \one
= \bar{TF^b}\, \one
= \bar{TF'}\, \one
,
\]
which proves the claim since $F' = U U\inv F' = UW$ with $w_e = u_e\inv f_e'$.
The last equality holds since all entries in $F^b$ are non-negative, so $F^b\, \one = F'\, \one$. The first equality holds since multiplying the commodities of a flow vector by $\pm 1$ does not change the absolute edge loads generated due to an oblivious routing. The only inequality holds, since
\begin{align*}
\bar{TF^*}\, \one
= \sum_{i=1}^k \bar{Tf_{i}^*}
&= \sum_{i=1}^k \bar{ \sum_e TF^*_{e,i}\one_e} \tag{since $f_i^* = \sum_e F^*_{e, i} \one_e$} \\
&\le \sum_{i=1}^k \sum_e \bar{TF^*_{e,i}\one_e} \tag{since $|a + b| \le |a| + |b|$} \\
&= \sum_{i,e} \bar{Tf^a_{e,i}} \tag{since $f^a_{e, i} = F^*_{e, i} \one_e$} \\
&= \bar{TF^a} \, \one
. \tag*{\qedhere}
\end{align*}
\end{proof}

\picontinuous*
\begin{proof}
Recall that $\Pi_r = \sqrt{R}\inv B L\pinv B\tp \sqrt{R}\inv $.
We first show that the map $\Pi: \R^m_{> 0} \to \R^{m \times m}$ is continuous.
The map $L: \R^m_{> 0} \to \R^{n \times n}$ that sends resistances to the corresponding Laplacian $B\tp R\inv B$ is continuous. Since the resistances are strictly positive, all matrices in $\range(L)$ are of the same rank. For Laplacians of the same rank, the pseudoinverse map is continuous~\cite[Theorem 4.2]{Rak97pseudo}. Since the $\sqrt{R}\inv$ map is continuous, the product of continuous maps is continuous, which shows continuity of $\Pi$.

We finish the proof by showing that continuity of $\Pi$ implies continuity of $\bar{\Pi}$. This follows from the fact that $| |a| - |b| | \le | a - b|$.
\end{proof}

\eigencontinuous*
\begin{proof}
Let $\{ H_k \}_{k \in \mathbb N}$ be a sequence of positive symmetric matrices converging to $H$. We first show that the maximum eigenvalues $\{ \lambda_k \}_{k \in \mathbb N}$ converge to $\lambda$.
Note that the maximum eigenvalue of a symmetric matrix $M$ is given by
\[
\max_{x: \|x\|_2 = 1} x\tp M x
\]
Thus
\[
\lambda_k - \lambda
= \max_{x: \|x\|_2 =1 } x\tp H_k x
- \max_{x: \|x\|_2 =1 } x\tp H x
\le \max_{x: \|x\|_2 =1 } x\tp (H_k - H) x
\le \|H_k - H\|_{2}
\]
Interchanging the roles of $H_k$ and $H$, we get the following inequality 
which proves the claim.
\[
\lambda - \lambda_k \le \|H - H_k\|_2
.
\]

Next, we show that the sequence of eigenvectors $\{v_k\}_{k \in \mathbb N}$ converge to $v$.
Suppose $v_k \not\to v$. Then there exists an $\eps > 0$ such that there exists a subsequence of $v_k$ which stays at distance at least $\eps$ from $v$. Since all $v_k$ lie on the unit sphere, they are bounded. Applying the Bolzano-Weierstrass theorem to this bounded sequence, there exists a convergent subsequence that converges to some $w \neq v$. We show that this leads to a contradiction.

Note that $w$ satisfies $\|w\|_2 = 1$ and $w \ge 0$. Using the fact that $H_k v_k = \lambda_k v_k$ for all elements of the convergent subsequence, we get that $Hw = \lambda w$.

Since $\lambda$ has a unique corresponding eigenvector, $w$ has to be $\alpha v$ for some $\alpha \in \R$. Since $w$ lies on the unit sphere, $\alpha \in \{ \pm 1 \}$. However, since $v$ is strictly positive and $w \ge 0$, $\alpha$ must be $1$ and $w$ must be $v$, which contradicts $w \neq v$.
\end{proof}

\compratioanynorm*
\begin{proof}
We have that
\begin{align*}
\rho(M_r, \| \cdot \|)
&= \| U\inv \bar{R\inv B L_r\pinv B\tp} U \| \tag{by \cref{lem:fkgscompratio}} \\
&= \| U\inv \sqrt{R}\inv \bar\Pi_r \sqrt{R} U \| \tag{by definition of $\bar{\Pi}_r$} \\
&= \| (\sqrt{R} U)\inv \bar\Pi_r (\sqrt{R} U) \|
\tag*{\qedhere}
\end{align*}
\end{proof}

\jensen*
\begin{proof}
Defining $\lambda_0 = 1 - \sum_{i=1}^\ell \lambda_i$ and $x_0 = 0$, we have that
\begin{align*}
f \left( \sum_{i = 1}^\ell \lambda_i x_i \right)
&= f \left( \lambda_0 x_0  + \sum_{i = 1}^\ell \lambda_i x_i \right) \\
&\le \lambda_0 f(x_0) + \sum_{i = 1}^\ell \lambda_i f(x_i) \tag{by Jensen's inequality} \\
&\le \sum_{i = 1}^\ell \lambda_i f(x_i) \tag{since $f(0) \le 0$}
\end{align*}
as required.
\end{proof}

\begin{restatable}{lemma}{Jnorm}
\label{lem:Jnorm}
Let $J \in \R^{m \times m}$ be the all-ones matrix. Then
$\|J\|_{2} = m$.
\end{restatable}
\begin{proof}
Consider the vector $v = (\sqrt{m^{-1}}, \sqrt{m^{-1}}, \ldots, \sqrt{m^{-1}})$. Then
\[
\|J\|_{2}
\ge \frac{\|Jv\|_2}{\|v\|_2}
= \|Jv\|_2
= m
\]
Also, for the all-ones vector $\one$, $J = \one \one\tp$. Thus,
\begin{align*}
\|J\|_{2}
= \max_{v: \|v\|_2 = 1} \|J v\|_{2}
&= \max_{v: \|v\|_2 = 1} \|\one \one\tp v\|_{2} \\
&= \max_{v: \|v\|_2 = 1} |\one\tp v| \cdot \|\one\|_{2} \tag{since $\one\tp v$ is a scalar} \\
&= \max_{v: \|v\|_2 = 1} |\one\tp v| \cdot \sqrt{m} \\
&\le \max_{v: \|v\|_2 = 1} \|\one\|_2 \cdot \|v\|_2 \cdot \sqrt{m} \tag{by Cauchy-Schwarz} \\
&= m \tag{since $\|v\|_2 = 1$}
\end{align*}
as required.
\end{proof}

\bibliographystyle{gamma}
\def\bibfont{\small}
\bibliography{Ref}

\end{document}